\documentclass{aa} 

\usepackage{graphicx}
\usepackage{txfonts}
\usepackage{lipsum}
\usepackage{subcaption}         
\usepackage{lscape}             
\usepackage{placeins}           
                    
\usepackage{hyperref}

\begin{document}

   \title{Galaxy multiplet alignments in the effective field theory of large-scale structure}


%
%
%
  \author{Casper Vedder\inst{1}\corrauth{vedder@strw.leidenuniv.nl} \and Nora Elisa Chisari\inst{2,1} \and Henk Hoekstra\inst{1}
        }

   \institute{Leiden Observatory, Leiden University, PO Box 9513, 2300 RA Leiden, The Netherlands \and Institute for Theoretical Physics, Utrecht University,
Princetonplein 5, 3584 CC, Utrecht, The Netherlands}

   \date{\today}

 
  \abstract
   {Multiplets are small sets of neighbouring galaxies that, unlike galaxy groups and clusters, need not be gravitationally bound. Their shapes have recently been proposed as tracers of intrinsic alignments, offering a higher signal-to-noise ratio than galaxy shapes. In this work, we demonstrate that their alignment statistics can be described within the effective field theory framework. We identify multiplets in the largest FLAMINGO hydrodynamical simulation and measure their two- and three-point alignment correlation functions with the matter field. By modelling the three-point signal using the third-order aperture-mass statistic, we recover the linear alignment amplitude $b_K$ inferred from linear-regime two-point statistics, finding percent-level agreement across several redshifts, galaxy samples, and multiplet-finding algorithms. We compare the quadratic bias parameters with predictions from the linear Lagrangian bias ansatz and find generally poorer agreement than for alignments using galaxy shapes, primarily driven by smaller multiplets. Accounting for their different mean ellipticities, FLAMINGO multiplets align several times more strongly than observed galaxy samples at similar number density, with amplitudes comparable to those of DESI DR2 multiplets. Our results show that multiplets can be consistently modelled as a spin-2 tracer of large-scale structure, supporting their use in cosmological analyses of spectroscopic surveys.}


   \maketitle
   \nolinenumbers

\section{Introduction}
Observations consistently show that the major axes of luminous red galaxies are preferentially aligned with the separation vector to neighbouring galaxies across the large-scale structure of the Universe \citep[see e.g.][]{siegel2026,paviot2026, murray2026}. This phenomenon, known as `intrinsic alignments' (see e.g. \citealt{chisari2025} for a review), is a cosmological probe whose applications include the potential detection of multiple early-Universe physical mechanisms, such as (anisotropic) non-Gaussianity \citep{schmidt2015,chisari2016, kurita2023}, magnetic fields and gravitational waves \citep{orlando2020}, parity violation \citep{philcox2024, kurita2026}, as well as late-universe phenomena such as the growth of structure \citep{okumura2023} or baryon acoustic oscillations \citep{vandompseler2023, xu2023}. For a long time, intrinsic alignments were detected only in massive tracers, such as luminous red galaxies and galaxy clusters, which align strongly but are too rare to fully exploit their cosmological potential. Recent detections of tangential alignments in blue galaxies, particularly disk galaxies \citep{paviot2026, murray2026}, extend the range of available tracers. However, their relatively weak alignment signals require very large samples for cosmological applications. The alignments of `multiplets', small sets of neighbouring galaxies whose shapes are traced by the positions of their members \citep{lamman2024}, have recently emerged as a promising avenue to overcome these limitations.

The two-point alignment correlation function of multiplets has been detected to high significance in the spectroscopic survey data of the Dark Energy Spectroscopic Instrument (DESI, \citealt{lamman2024, lamman2026}), as well as their clustering correlation function \citep{wang2026}. On large scales, the intrinsic alignments of multiplets are described well by assuming a linear proportionality between multiplet shapes and the projected tidal field of the matter distribution.  However, this model is expected to be valid only on large, linear scales and does not account for nonlinear effects, selection effects, or deviations from a standard cosmology. If multiplets are another spin-$2$ biased tracer of the large-scale structure, we hypothesize that their shape correlations should be describable using standard tools developed for intrinsic alignments, and that they would thus also carry similar cosmological information. 
In addition, their three-point correlations should also be significant and well described by these tools, as has been demonstrated for simulated galaxies and haloes \citep{bakx2026,vedder2026}.

In this work, we test these hypotheses by measuring the three-point statistics of multiplets using an estimator known as `aperture masses' in the large-volume FLAMINGO cosmological hydrodynamical simulation. We find that these statistics are well described on linear and quasi-linear scales by the effective field theory (EFT) model of intrinsic alignments \citep{vlah2020,bakx2023}, with consistent model parameters recovered from the two- and three-point statistics. Furthermore, we show that, similarly to dark matter haloes, multiplets containing a sufficiently large number of galaxies approximately satisfy the `linear Lagrangian bias ansatz'. This suggests that their shapes are established at early times and subsequently evolve passively through advection as large-scale structure develops. In contrast, for multiplets consisting of mostly galaxy pairs, we find significant discrepancies in the density-weighting parameter, as compared to this ansatz. 

The remainder of this paper is organised as follows. In Section \ref{sec:samp_estimator}, we introduce our galaxy and multiplet samples and the estimators used in our analysis. Section \ref{sec:modelling} describes the theoretical modelling, while Section \ref{sec:results} presents and discusses our results. Finally, we summarise our findings and present our conclusions in Section \ref{sec:concl}. 

\section{Multiplet sample and estimators}\label{sec:samp_estimator}
\subsection{FLAMINGO simulations and multiplet sample}
We use the largest simulation from the FLAMINGO suite of cosmological hydrodynamical simulations \citep{Schaye2023}, L2p8\_m9, which has a box size of 2.8 Gpc on a side, an initial gas particle mass of $m_{\rm g}=1.07\times10^9\,{\rm M}_\odot$, and a dark matter particle mass of $m_{\rm cdm}=5.65\times10^9\,{\rm M}_\odot$.\footnote{The FLAMINGO simulation data are publicly available at \url{https://flamingo.strw.leidenuniv.nl} and are described in \citet{flamingo2026}.} For further details on the numerical methods and physical models adopted in the simulations, we refer the reader to \citet{Schaye2023, Kugel2023}. To construct our galaxy sample, we use subhaloes identified with HBT-HERONS \citep{moreno2025}, with positions (the most-bound particle) and numbers of bound stellar particles taken from the SOAP catalogues \citep{2025soap}. For our main galaxy position samples, we select all galaxies containing more than 50 stellar particles ($N_\star>50)$. Additionally, we randomly select 10 million dark matter particles as tracers of the underlying dark matter distribution, allowing us to investigate multiplet alignments with respect to the dark matter field. For comparison, we also include measurements using the inertia tensors of galaxy and halo shapes. These are described in Appendix \ref{app:galaxycatalog}.

From the galaxy positions, we construct our multiplet sample largely following the methodology of \citet{lamman2024}. For each galaxy, we identify either all neighbours (friends-of-friends, FoF) or only the nearest neighbour within a maximum three-dimensional separation $l$. Unlike \citet{lamman2024}, who adopt a cylindrical linking volume with separate transverse ($l_\perp$) and line-of-sight ($l_\parallel$) linking lengths to account for redshift-space distortions, we use a spherical linking volume. Our primary motivation for adopting a spherical volume is to avoid the orientation-dependent selection effects introduced by a cylindrical volume, which, if not modelled, could bias the inferred alignment signal (similar to e.g. \citealt{hirata2009, krause2011}). A cylindrical linking volume may help suppress the contribution from redshift-space distortions (RSD), but at the cost of an anisotropic selection that may require additional modelling (Appendix \ref{app:selectioneffects}).

Once the galaxies have been linked, we apply a union-find algorithm to identify the connected components of the resulting graph. Each component defines a multiplet, with $n$ denoting the number of member galaxies. We take the centre of each multiplet to be the mean position of its member galaxies, which we also use as the position of the multiplet. As emphasized by \citet{lamman2024}, these multiplets are not necessarily gravitationally bound systems. We therefore compare their alignment properties with those of individual galaxies and of `single-halo multiplets', formed by all $N_\star>50$ galaxies that share a host halo, without any linking length or mass cut; the latter can be interpreted as a broadly defined galaxy cluster sample, especially for $n\geq11$.

For each multiplet, we calculate the second moments $Q_{ij}$ of the galaxy positions relative to the multiplet centre and, taking the $z$-axis as the line of sight (LOS), define the complex projected Cartesian ellipticity as
\begin{equation}\label{eq:secmoment}
E_c \equiv E_{c,1}+iE_{c,2}=\frac{3}{2}\frac{Q_{xx}-Q_{yy}+2iQ_{xy}}{Q_{xx}+Q_{yy}+Q_{zz}}.
\end{equation}
    For a multiplet consisting of two galaxies, this simplifies to $E_c=\frac{3}{2}(1-\mu^2)e^{2i\phi}$, where $\phi$ is the angle between the projected separation vector and the $x$-axis, and $\mu$ is the cosine of the angle between the separation vector and the line of sight. The factor $\frac{3}{2}$ is included to make it comparable to ellipticities normalised by the two-dimensional trace, $Q_{xx}+Q_{yy}$. We normalize by the full three-dimensional trace of $Q_{ij}$, rather than its projected two-dimensional trace, to avoid introducing additional LOS dependence \citep[Appendix B]{bakx2023}. This choice facilitates a consistent description within the EFT framework introduced in Section \ref{sec:modelling}. While the full three-dimensional information is generally inaccessible for individual galaxies in observations, it can be estimated for multiplets using spectroscopic redshifts, albeit with contamination from RSD.\footnote{As discussed in \citet{bakx2023}, the 2D trace projection can, in principle, be modelled explicitly by including operators contracted with the line-of-sight direction. Such operators may also be required to account for redshift-space distortions. The optimal choice of estimator is therefore not obvious a priori.}

We investigate the effects of cylindrical linking, the shape normalization and RSD in Appendix \ref{app:selectioneffects}, while our main analysis is performed in real space (except Fig. \ref{fig:obscomparison}, where we use RSD shapes), using the spherical linking volume and the 3D trace normalization.

We choose to use the full shape rather than only the orientation (as adopted by \citealt{lamman2024}), since the two approaches yield comparable signal-to-noise ratios (SNRs) in our case. None of our qualitative results, however, depend on this choice.
\subsection{Aperture mass statistics}
We decompose the ellipticity of multiplets into tangential and cross components with respect to a direction with polar angle $\beta$, measured from the $x$-axis of the frame in which $E_{c,1}$ and $E_{c,2}$ are defined,
\begin{equation}
E_{\mathrm{t}} + iE_{\times} = -E_c\,e^{-2i\beta}.
\end{equation}
The minus sign follows the weak-lensing convention: $E_{\mathrm{t}} > 0$ when the major axis is perpendicular to the reference direction (tangential alignment), and $E_{\mathrm{t}} < 0$ when it is parallel to it (radial alignment).

Two-point information can be extracted by projecting shapes relative to the positions of other tracers, as we do to constrain our large-scale alignment amplitude, while three-point information can be obtained by projecting relative to a point of the triangle formed by a triplet (see e.g. \citealt{Schneider2003,Schneider2005G3L}). Rather than working directly with the three-point correlation function (3PCF), we use the aperture mass statistic \citep{schneider1996},  which is a projected real space statistic that allows for a clean separation of $E$- and $B$-modes while also being relatively local in Fourier space \citep{crittenden2002}. Both properties facilitate the comparison with theoretical predictions.

The aperture-mass statistics $M_{\rm ap}$ and $M_\times$ quantify the tangential and cross components of the alignment field around a position $\mathbf{r}_\perp$, weighted by a radially symmetric filter $Q_R$. Equivalently, these statistics can be expressed in terms of the corresponding $E$- and $B$-mode fields using a related compensated filter $U_R$:
\begin{align}
  M_{{\rm ap}/\times}(R;\mathbf{r}_\perp)
  &=
  \int {\rm d}^2 r'_\perp\,
  Q_R\big(|\mathbf{r}'_\perp-\mathbf{r}_\perp|\big)\,
  E_{{\rm t}/\times}(\mathbf{r}'_\perp)
  \label{eq:Map_Q}
  \\
  &=
  \int {\rm d}^2 r'_\perp\,
  U_R\big(|\mathbf{r}'_\perp-\mathbf{r}_\perp|\big)\,
  E_{{\rm E}/{\rm B}}(\mathbf{r}'_\perp),
  \label{eq:Map_U}
\end{align}
where the two filters are related by 
\begin{equation}
  Q_R(r_\perp)
  =
  \frac{2}{r_\perp^2}
  \int_0^{r_\perp}
  {\rm d}r'_\perp\,
  r'_\perp\, U_R(r'_\perp)
  -
  U_R(r_\perp).
  \label{eq:QUclassical}
\end{equation}
Similarly, the aperture number-count statistic $N(R;\mathbf{r}_\perp)$ is defined by
\begin{equation}
  N(R;\mathbf{r}_\perp)
  =
  \int {\rm d}^2 r'_\perp\,
  U_R\big(|\mathbf{r}'_\perp-\mathbf{r}_\perp|\big)\,
  n(\mathbf{r}'_\perp).
  \label{eq:Naperture}
\end{equation}
Here, $n(\mathbf{r}_\perp)$ denotes the projected number-density field of the dark matter particles, normalized by its mean. Throughout this work, we use the filter introduced by \citet{crittenden2002}
\begin{equation}\label{eq:crittenden}
    U_R(r_\perp) = \frac{1}{2\pi R^2}\left(1 - \frac{r^2_\perp}{2R^2}\right) e^{-\frac{r_\perp^2}{2R^2}}.
\end{equation}
As this filter is compensated, it nulls the two-point contributions to the 3PCF that arise from probing the position field rather than its fluctuations \citep{Schneider2005G3L}.

Cosmological information is then extracted by taking moments of these aperture masses. Although these aperture-mass moments can be estimated directly (see e.g. \citealt{porth2021}), it is often more practical to estimate the aperture-mass moments via the 3PCF. Hence, this is the approach we follow in this work. In this case, the aperture statistics are estimated as
\begin{align}
  &\left\langle
  N(R_1)N(R_2)M_{\rm ap}(R_3)
  \right\rangle
  \nonumber\\
  &=
  \int_0^\infty {\rm d}r_\perp^{(1)}\,r_\perp^{(1)}
  \int_0^\infty {\rm d}r_\perp^{(2)}\,r_\perp^{(2)}
  \int_0^{2\pi} {\rm d}\phi
  \nonumber\\
  &\quad\times
  {\rm Re}\Big[
  G\left(r_\perp^{(1)},r_\perp^{(2)},\phi\right)
  \mathcal{A}_{NNM}\left(
  r_\perp^{(1)},r_\perp^{(2)},\phi
  \mid R_1,R_2,R_3
  \right)
  \Big],
  \label{eq:NNMap}
\end{align}
where $G$ is the position--position--shape 3PCF and the kernel function $\mathcal{A}_{NNM}$ was first derived by \citet{Schneider2005G3L} and can be found in their Appendix A.  Formally, the radial integrals extend from zero to infinity. In practice, it is sufficient to integrate over a finite range $r_{\min} \ll R \ll r_{\max}$, where $r_{\min}$ and $r_{\rm max}$ denote the lower and upper bound of the 3PCF respectively. 

Rather than using the fully projected 3PCF, we retain only triplets where the position tracers are close along the line of sight to the shape tracers, $|\Pi_{ij}| \leq \Pi_{\rm max}$, with $\Pi_{\rm max} =20\,{\rm Mpc}$, $i$ the label of the shape tracer and $j$ the label of the position tracer. Since the aperture filter already restricts the transverse separations, only triplets that are close in three dimensions contribute to the aperture statistics. 

For our two-point measurements, we estimate the projected matter--shape cross-correlation $w_{\rm m+}$ and the position autocorrelation $w_{\rm gg}$, as defined in Appendix~\ref{app:npcf}. We adopt $\Pi_{\max} = 50\,\mathrm{Mpc}$ for these measurements, since they extend to substantially larger transverse separations than our three-point measurements. Our two-point correlation function (2PCF) and 3PCF measurements are done using {\tt TreeCorr}\footnote{\url{https://github.com/rmjarvis/TreeCorr}} \citep{Jarvis2004}, and described in Appendix \ref{app:npcf}. Furthermore, the covariance matrix and fitting method are discussed in Appendix \ref{app:covariance}.

\section{Modelling}\label{sec:modelling}
Like galaxy shapes, multiplet shapes are obtained by projecting a three-dimensional trace-free tensor onto the sky. This motivates describing their alignment statistics within the EFT framework developed for intrinsic galaxy alignments (e.g., \citealt{vlah2020,bakx2023}).

We describe the three-dimensional shape of each multiplet through the traceless part of its second-moment tensor $Q_{ij}$, defining the shape field
\begin{equation}\label{eq:inertiatensor}
g_{ij}(\mathbf{x}) =
\frac{\operatorname{TF}\left[Q_{ij}(\mathbf{x})\right]}
{\left\langle\operatorname{Tr}Q\right\rangle},
\end{equation}
where $\operatorname{TF}$ denotes the trace-free part and the denominator sets the overall normalization. Note that this normalization is arbitrary, as long as it transforms as a scalar under 3D rotations and can be expanded in perturbation theory \citep{bakx2023}. In Eq. \eqref{eq:secmoment}, we normalize by the individual 3D trace.

Projecting onto the sky then yields the same spin-2 combination $Q_{xx}-Q_{yy}+2iQ_{xy}$, divided by the chosen scalar normalization. In particular, normalization by the individual 3D trace recovers the ellipticity defined in Eq.~\eqref{eq:secmoment} up to a constant prefactor, which we absorb into the bias parameters.

We can decompose the projected shape field into $E$- and $B$-modes using the projection operators derived in \citet{bakx2025}. In Fourier space, the $E$-mode is given by
\begin{equation}
E_E(\mathbf{k}) =
M^E_{ij}(\hat{\mathbf{k}},\hat{\mathbf{n}})
\,g_{ij}(\mathbf{k}),
\end{equation}
where $\hat{\mathbf{n}}$ denotes the line-of-sight direction. Hence, we model the shapes of the multiplets in 3D, and subsequently project them to obtain the $E$ and $B$ contributions. We model the underlying three-dimensional shape field using the standard EFT bias expansion for intrinsic alignments. Up to second order in perturbations, and neglecting stochastic contributions\footnote{We focus on the cross-correlation with dark matter particles, which has no stochastic contribution \citep{bakx2025}. Moreover, stochastic terms only contribute at zero lag and therefore do not affect the 3PCF.}, this gives
\begin{equation}
g_{ij} = b_K K_{ij} + b_{\delta K}\,\delta K_{ij} + b_{KK}\,\mathrm{TF}(K^2)_{ij} + b_t\, t_{ij},
\end{equation}
where the specific operators can be found in \citet{bakx2023}.

To connect the EFT model to the aperture-mass statistic, we consider the matter--matter--$E$ bispectrum, defined as
\begin{multline}
\left\langle \delta(\mathbf{k}_1)\,\delta(\mathbf{k}_2)\,E_E(\mathbf{k}_3) \right\rangle
= \\ (2\pi)^3\,\delta^{\rm D}(\mathbf{k}_1+\mathbf{k}_2+\mathbf{k}_3)\,
B_{\delta\delta E}(\mathbf{k}_1,\mathbf{k}_2,\mathbf{k}_3),
\end{multline}
which, at tree-level, has the following deterministic part \citep{bakx2025}
\begin{align}
B_{\delta\delta E}(\mathbf{k}_1,\mathbf{k}_2,\mathbf{k}_3)
={}& b_K(1-\mu_3^2)P_{\rm L}(k_3)
\sum_{a=1}^{2}
F_2(\mathbf{k}_a,\mathbf{k}_3)P_{\rm L}(k_a)
\nonumber\\
&+2\sum_{\mathcal O}b_{\mathcal O}
\mathcal K^E_{\mathcal O}(\mathbf{k}_1,\mathbf{k}_2)
P_{\rm L}(k_1)P_{\rm L}(k_2),
\label{eq:BddE}
\end{align}
where $\mu_3$ is the cosine of the angle between the line-of-sight and $k_3$, $F_2$ is the standard SPT kernel \citep{bernardeau2002}, $\mathcal{O}\in\{K, \delta K, KK, t\}$ and 
$\mathcal{K}^{E}_{\mathcal{O}}(\mathbf{k}_1,\mathbf{k}_2)
\equiv M^E_{ij}(\hat{\mathbf{k}}_3,\hat{\mathbf{n}})
\,\mathcal{K}^{(2)}_{\mathcal{O},ij}(\mathbf{k}_1,\mathbf{k}_2)$. The specific kernels can be obtained via Appendix A of \citet{bakx2025}.

We also note that $b_K$, which alone sets the large-scale two-point limit, is related to the commonly measured $A_{\rm IA}$ by (e.g. \citealt{joachimi2011})
\begin{equation}\label{eq:aia}
b_K=-2 A_{\mathrm{IA}} C_1 \frac{\rho_{\mathrm{crit}} \Omega_{\mathrm{m}, 0}}{D(z)} .
\end{equation}
$\Omega_{\rm m,0}$ is the matter density parameter at $z=0$, $A_{\rm IA}$ is the alignment amplitude with $C_1\rho_{\rm crit}=0.0134$ fixed by convention, and $D(z)$ is the growth function normalised  to unity at $z=0$.

The bispectrum can then be connected to the aperture mass statistic as described in the previous section by performing the following integral transformation \citep{vedder2026}
\begin{multline}\label{eq:apertureintegral}
\left\langle N(R_1) N(R_2) M_{\rm ap}(R_3) \right\rangle = \\
\begin{aligned}
&\frac{1}{(2\pi)^5} \int 
  k^{(1)}_\perp \, \mathrm{d}k^{(1)}_\perp \, \mathrm{d}k^{(1)}_\parallel \,
  k^{(2)}_\perp \, \mathrm{d}k^{(2)}_\perp \, \mathrm{d}k^{(2)}_\parallel \, \mathrm{d}\phi \\
&\quad \times \tilde{W}_\Pi(k^{(1)}_\parallel) \, \tilde{W}_\Pi(k^{(2)}_\parallel) \,
             \tilde{U}_{R_1}(k^{(1)}_\perp) \, \tilde{U}_{R_2}(k^{(2)}_\perp) \\
&\quad \times \tilde{U}_{R_3}(||\mathbf{k}^{(1)}_\perp + \mathbf{k}^{(2)}_\perp||) \,
             B_{\delta \delta E}(k^{(1)}_\perp, k^{(2)}_\perp, k^{(1)}_\parallel, k^{(2)}_\parallel, \phi),
\end{aligned}
\end{multline}
where $\widetilde{W}_\Pi(k_\parallel)=\sin(\Pi_{\rm max} k_\parallel)/(k_\parallel \Pi_{\rm max})$ is the Fourier transform of the line-of-sight top-hat of half-width $\Pi_{\max}$, and $\tilde{U}$ is the Fourier transform of the \citet{crittenden2002} filter, given by Eq. \eqref{eq:crittenden}. 

In general, all bias parameters must be treated as independent, as each can encode contributions from the underlying small-scale physics. However, assuming that alignments are linear in Lagrangian space and subsequently evolve solely through passive advection (linear Lagrangian bias, LLB), the second-order bias parameters can be expressed in terms of the linear ones. This leads to the following co-evolution relations \citep{schmitz2018, akitsu2023}:
\begin{equation}
b_{KK} = -b_K, \qquad b_{\delta K} = \left(b_1-\tfrac{2}{3}\right)b_K, \qquad b_t = \tfrac{5}{2}b_K,
\end{equation}
where $b_1$ is the linear density bias corresponding to the shape sample. Although these relations are not expected to hold exactly, previous studies have shown that they provide reasonable approximations for simulated haloes and luminous red galaxies (LRGs) \citep{akitsu2023, chen2024, maion2024, vedder2026}. Hence, we test whether these relations hold for multiplets as well.

We model our two-point statistics on large scales ($r_\perp \geq 70\,\mathrm{Mpc}$) using linear bias and alignment models. We calculate the projected correlation functions without the Limber approximation (see e.g. \citealt{blazek2011}) using the publicly available code \texttt{GNAT}\footnote{\url{https://github.com/DennisNeumann97/GNAT}}, which employs \texttt{mcfit}\footnote{\url{https://github.com/eelregit/mcfit}} \citep{Li2019mcfit} to perform the required transforms using FFTLog.

The linear power spectra are computed using {\tt CAMB} \citep{lewis2000} at the fiducial FLAMINGO cosmology through its {\tt CCL} \citep{chisari2019} interface, while the integral in Eq.~\eqref{eq:apertureintegral} is evaluated using {\tt vegas} \citep{vegas}.

\section{Results}\label{sec:results}
\begin{figure}
    \centering
    \includegraphics[width=\linewidth]{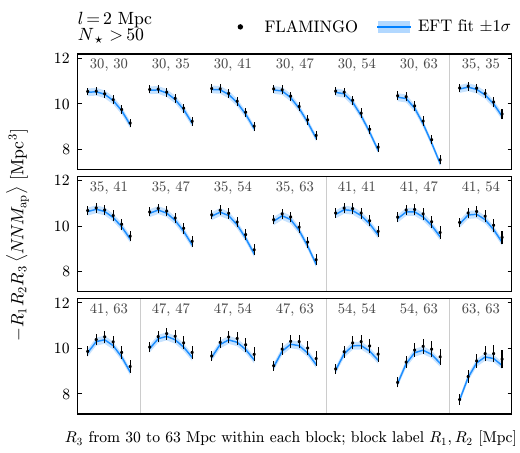}
    \caption{The third-order aperture statistics $\langle NNM_{\rm ap}\rangle(R_1,R_2,R_3)$, for correlations between FoF multiplets with a linking length of $l=2$ Mpc and dark matter particles. The best fit EFT predictions are overplotted and are in good agreement with the measurements.}
    \label{fig:dv}
\end{figure}
In Fig. \ref{fig:dv}, we compare the EFT model predictions with our three-point aperture mass measurements for the FoF $l=2$ Mpc sample over the fitting range of 30--63 Mpc. We select the upper bound to stay comfortably below the 560 Mpc maximum separation of the measured 3PCF, and larger radii add negligible SNR. This choice is conservative. The EFT model provides a good fit over this range, with reduced chi-squared values of $\chi^2_{\mathrm{red}} \sim 1$ across the different samples. This is in line with the results for galaxies in \citet{vedder2026}. At smaller separations, either the reduced chi-squared deviates significantly from unity or the inferred $b_K$ begins to drift away from its two-point value. 
\begin{figure}
    \centering
    \includegraphics[width=\linewidth]{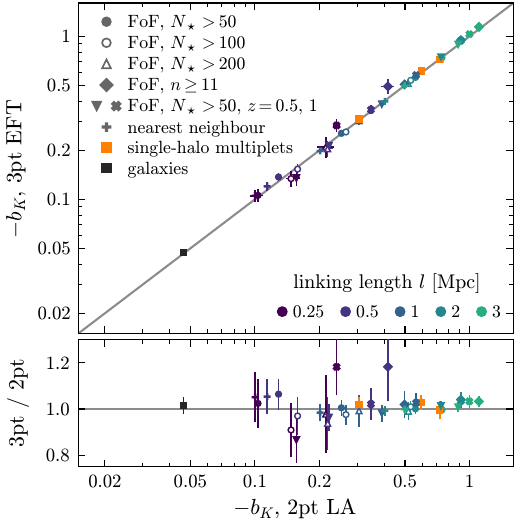}
    \caption{Comparison of the linear bias parameter $b_K$ inferred from an EFT fit to $\langle NNM_{\rm ap}\rangle$ with an independent large-scale fit obtained via $w_{\rm m+}$ at scales exceeding $70\,\mathrm{Mpc}$. We show galaxies, single-halo multiplets (all members of one host halo, $n \geq 2$, 6 and 11), and FoF and nearest-neighbour multiplets of galaxies with $N_\star > 50$, coloured by linking length $l$. For the FoF multiplets we also show those with $n \geq 11$, those built from galaxies with $N_\star > 100$ and 200, and the $N_\star > 50$, $n \geq 2$ multiplets at $z = 0.5$ and 1; all other samples are at $z = 0$.}
    \label{fig:2pt3ptbk}
\end{figure}

To assess consistency with two-point measurements, we compare the inferred $b_K$ with the large-scale value measured via $w_{\rm m+}$ obtained by fitting a linear alignment model over 70--500 Mpc. Agreement between the two provides a good consistency test, as the large-scale two-point measurements constrain $b_K$ using only linear information, reaching percent-level precision for our highest SNR measurements, whereas the three-point measurements probe much smaller scales and rely entirely on nonlinear information. We show agreement between the two for a large set of shape-tracers in Fig. \ref{fig:2pt3ptbk}. We show the inferred $b_K$ for galaxies, multiplets containing at least 2, 6, or 11 galaxies from the same host halo, and FoF and nearest-neighbour multiplets for several linking lengths, redshifts, and galaxy-selection thresholds. The single-halo multiplets can be seen as proxies for galaxy cluster shapes, as the positions of their member galaxies trace the shape of the host halo. A single factor fitted to all samples gives $b_K^{\mathrm{3pt}}/b_K^{\mathrm{2pt}} = 1.008 \pm 0.014$ (including the correlations between samples), and the high-SNR samples agree within 1--3 per cent. This highlights the generality of the EFT framework and its applicability to any spin-2 tracer, covering multiplets selected in several distinct ways.

\begin{figure}
    \centering
    \includegraphics[width=\linewidth]{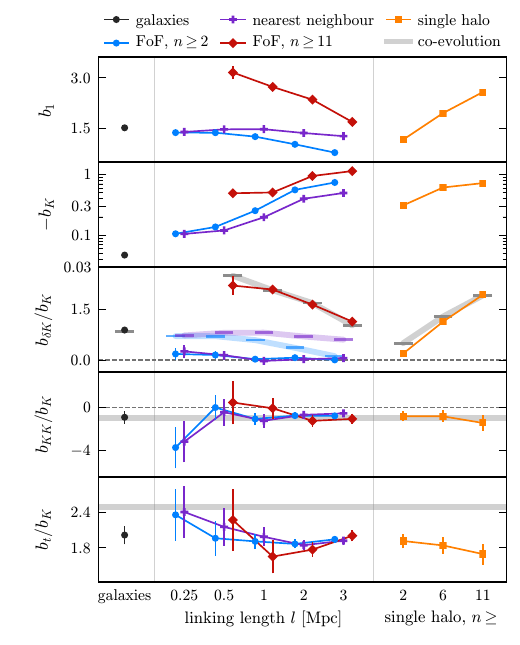}
    \caption{Overview of the linear and quadratic bias parameter measurements. For $b_1$ we show measurements via $w_{gg}$, while for the other bias parameters we show the results obtained from our fits to $\langle NNM_{\rm ap}\rangle$. We show galaxies, single-halo multiplets (all members of one host halo, $n \geq 2$, 6 and 11), and FoF and nearest-neighbour multiplets of galaxies with $N_\star > 50$. The bands denote the prediction from co-evolution, which for $b_{\delta K}$ depends on $b_1$.}
    \label{fig:quadraticbias}
\end{figure}

We show the bias parameters as a function of linking length $l$ in Fig. \ref{fig:quadraticbias}. For comparison, we also show our galaxy sample and our sample of `single-halo' multiplets. In general, we note that the linear `multiplet bias' $b_1$ decreases with linking length, while the magnitude of the linear alignment parameter $b_K$ increases. This contrasts with the commonly observed relation between alignment strength and halo mass (e.g. \citealt{vanuitert2017, fortuna2025, paviot2026}). The alignment of massive galaxies is closely linked to that of their host haloes. Consequently, the alignment amplitude depends on halo mass, with more massive, more strongly biased haloes typically exhibiting stronger alignments. Multiplets, on the other hand, can connect galaxies residing in distinct haloes and therefore do not necessarily follow the same mass dependence. Indeed, for multiplets composed of galaxies belonging to the same host halo, we recover the conventional mass dependence. Remarkably, despite these differences, the same EFT framework provides a consistent description of all samples.

In the same figure, we show the quadratic bias parameters and compare them with the co-evolution relations. The parameter $b_{KK}$ is relatively poorly constrained but is generally in agreement with the co-evolution prediction. By contrast, $b_t$ is well constrained for the high-SNR samples, where we find $b_t \simeq 2b_K$ for every tracer. This ratio is stable across samples and systematically below the co-evolution prediction, which predicts $b_t=2.5 b_K$. 

The largest deviations from the co-evolution predictions are found for $b_{\delta K}$. For the $N_\star > 50$, $n \geq 2$ multiplets at $z = 0$, $b_{\delta K}$ is close to zero at all linking lengths for both the FoF and nearest-neighbour finders, even though $b_1$ ranges from 0.78 to 1.48 across these samples. Increasing the minimum number of galaxies per multiplet to $n \geq 11$ brings $b_{\delta K}$ into agreement with the co-evolution prediction, suggesting that the discrepancy is driven by the smaller multiplets. Writing $b_{\delta K} = b_1 b_K + \tilde{b}_{\delta K}$, the first term accounts for density weighting, since multiplet shapes are only observed at multiplet positions, while the second is the $\delta K$ bias of the volume-weighted shape field. A vanishing $b_{\delta K}$ thus requires $\tilde{b}_{\delta K} \approx -b_1 b_K$, so $\tilde{b}_{\delta K}$ changes with the finder and linking length simultaneously with $b_1$. This cancellation is not generic, however: increasing $N_\star$ raises $b_1$ while leaving $\tilde{b}_{\delta K}/b_K$ nearly unchanged, and at higher redshift $\tilde{b}_{\delta K}/b_K$ moves towards its co-evolution value of $-2/3$ for $l \geq 1$\,Mpc (as we will discuss later).

\begin{figure}
    \centering
    \includegraphics[width=\linewidth]{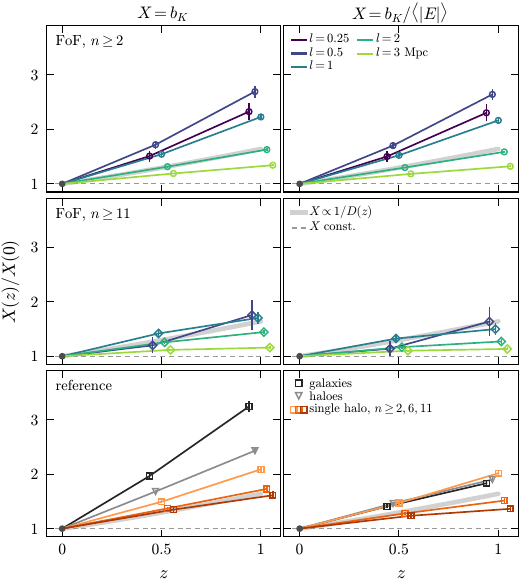}
    \caption{Redshift evolution of the linear alignment amplitude for several samples considered in this work. Both columns show $X(z)/X(0)$, with $X=b_K$ in the left column and $X=b_K/\langle |E| \rangle$ in the right column, where $\langle |E| \rangle$ is the mean ellipticity magnitude of each sample. The grey band indicates the redshift dependence expected for a constant intrinsic alignment amplitude $A_{\rm IA}$, proportional to $1/D(z)$.
}
    \label{fig:zdep}
\end{figure}

We investigate the redshift dependence of our model parameters by analysing snapshots at different redshifts. We first examine the evolution of $b_K$, shown in Fig. \ref{fig:zdep}. We find a clear trend: multiplets with larger linking lengths and those containing more galaxies show a weaker redshift dependence. A similar trend is visible when comparing single-halo multiplets with the galaxy and halo samples. The former probe the shape of their host halo on larger spatial scales, whereas the shapes of the latter are determined using particles within their respective half-mass radii. Their stronger redshift dependence suggests that the evolution of $b_K$ becomes weaker as the spatial scale on which shapes are probed increases. However, this difference is mostly due to the evolution of the mean ellipticity: the galaxies and haloes become rounder towards low redshift, and per unit shape ($b_K/\langle|E|\rangle$, right column of Fig.~\ref{fig:zdep}) their evolution (1.8 and 1.9) is close to that of the single-halo multiplets (1.4--2.0). The trends among the FoF multiplets remain, since their mean ellipticity barely changes with redshift.

\begin{figure}
    \centering
    \includegraphics[width=\linewidth]{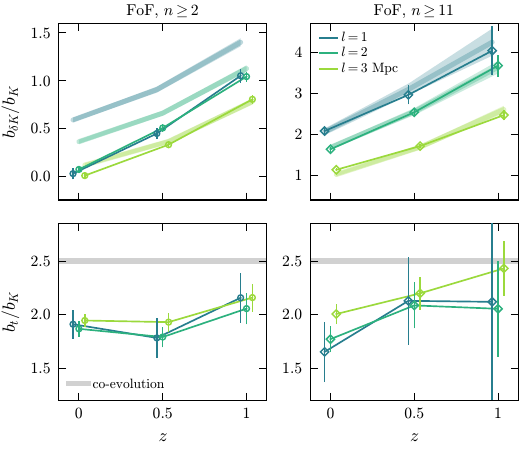}
    \caption{Redshift evolution of the density-weighting and velocity-shear parameters for the FoF multiplet samples at $z \in \{0, 0.5, 1\}$ and linking lengths $l \in \{1, 2, 3\}\,\mathrm{Mpc}$. The corresponding co-evolution relations are overplotted for comparison. We omit $b_{KK}$ as it is generally poorly constrained.}
    \label{fig:zbias}
\end{figure}

We also examine the redshift dependence of the two best-constrained quadratic bias parameters, $b_t$ and $b_{\delta K}$, normalised  by the overall amplitude evolution of $b_K$, in Fig. \ref{fig:zbias}.  Here, we see that the density weighting of the $n\geq2$ sample moves towards the co-evolution relations with redshift, while the $n\geq11$ sample remains consistent with the co-evolution predictions. The velocity shear parameter remains stable in both cases at roughly $2 b_K$. 

\begin{figure}
    \centering
    \includegraphics[width=1\linewidth]{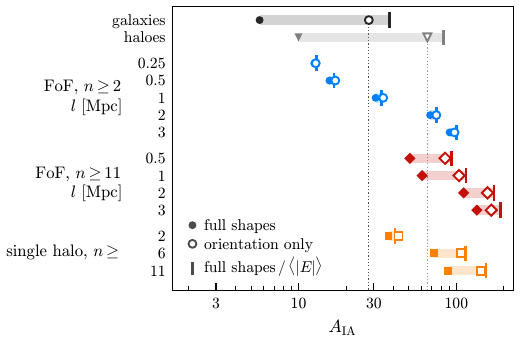}
    \caption{Comparison of the intrinsic alignment amplitude, $A_{\rm IA}$, inferred from two-point measurements for different shape tracers: galaxies, haloes, FoF multiplets of galaxies with $N_\star > 50$ with $n \geq 2$ and $n \geq 11$, and single-halo multiplets (comprising members of the same host halo) with $n \geq 2$, 6, and 11, all at $z=0$. We show results obtained using the orientation angle alone, the full shapes, and the full shapes divided by the mean ellipticity $\langle|E|\rangle$. We do not include the shear responsivity, $2 \mathcal{R} = 2 - \langle |E|^2 \rangle$, by which weak-lensing analyses divide ellipticities to obtain shear estimates. It is close to unity for the $n \geq 2$ multiplets, whose ellipticities are close to unity, but approaches 2 for the galaxies and haloes. The relation between $b_K$ and $A_{\rm IA}$ is given in Eq.~(\ref{eq:aia}).}
    \label{fig:aiacomparison}
\end{figure}

To compare with the literature, we relate the overall amplitude to that obtained from galaxy and halo shapes, as well as from the single-halo multiplets. The galaxy sample is broadly representative of a massive, LRG-like population \citep{herle2026}, while the $n \geq 11$ single-halo multiplets are broadly comparable to a galaxy cluster sample. However, as the typical ellipticities of the different tracers differ by up to an order of magnitude, and this largely sets the scale of the measurement, a direct comparison is difficult. A fairer comparison therefore uses orientation angles alone, which dominate the alignment signal \citep{okumura2009}. In Fig.~\ref{fig:aiacomparison} we show the amplitude fitted to orientations only, to the full shapes, and to the full shapes with the ellipticity divided out. For all tracers, the orientation angle drives the amplitude: dividing out the ellipticity gives an amplitude comparable to the orientation-only case. On this footing, large linking length multiplets align significantly more strongly than massive galaxies and comparably to massive haloes. Multiplets made up of many galaxies show a considerably larger amplitude still. Multiplets therefore align as strongly as massive haloes or more so, with the advantage that, unlike haloes, they are directly observable and available in large numbers. 

This becomes clearer when comparing the SNRs of the different tracers, which we discuss in more detail in Appendix \ref{app:snr}. We find that the $n\geq2$ multiplets (FoF with $l$ = 3 Mpc and nearest neighbour with $l$ = 4 Mpc) consistently achieve a higher SNR than both the massive galaxies and the cluster-like $n\geq11$ single-halo multiplets. Relative to the galaxies, the gain is a factor 1.9--2.4 for two-point and 1.4--2.2 for three-point statistics. Relative to the single-halo multiplets, it is 2.4--3.3 and 1.4--2.1, respectively. In both cases the gain is largest at $z = 1$. This is because the number of massive galaxies or galaxy clusters decreases rapidly with redshift, whereas lower-mass galaxies, which exhibit weaker individual alignment signals but can still be used to construct multiplets, remain abundant. The gain therefore mainly arises because multiplets turn these abundant, weakly aligned galaxies into strongly aligned tracers; for the same $N_\star > 300$ parent galaxies, multiplets and galaxy shapes reach comparable SNRs in FLAMINGO (Appendix~\ref{app:snr}). 

\begin{figure}
     \centering
     \includegraphics[width=1\linewidth]{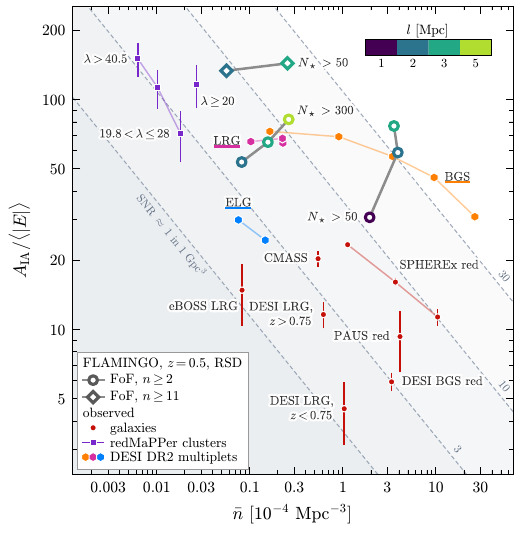}
    \caption{Alignment amplitude against number density for our multiplet samples at $z = 0.5$ (open markers) and for observed samples (filled markers): redMaPPer clusters \citep{vanuitert2017, shi2024}, galaxies from BOSS CMASS and eBOSS \citep{hervanpeters2025}, DESI \citep{paviot2026}, PAUS \citep{navarrogirones2026} and SPHEREx \citep{murray2026}, and the multiplet alignment measurements from DESI DR2 \citep{lamman2026}. The FLAMINGO multiplets are FoF groups of galaxies with $N_\star > 50$ or $N_\star > 300$ star particles, identified in redshift space and coloured by linking length; circles show $n \geq 2$ and diamonds $n \geq 11$. As the different tracers have very different ellipticities, each amplitude is divided by the mean ellipticity of its shape sample. $\bar n$ is the number of shapes per comoving volume. Dashed lines show the approximate signal-to-noise ratio of $A_{\rm IA}$ measured from $w_{m+}$ at 70--500\,Mpc in a $1\,{\rm Gpc}^3$ volume, assuming shape-noise-dominated errors. The densest multiplet samples are instead limited by sample variance, so the lines overestimate their signal-to-noise ratio.}
     \label{fig:obscomparison}
 \end{figure}

In Fig. \ref{fig:obscomparison}, we compare our multiplets with observed alignment measurements. For galaxies these are the BOSS CMASS and eBOSS LRG measurements of \citet{hervanpeters2025} and the DESI measurements of \citet{paviot2026}, all based on UNIONS shapes, as well as the PAUS measurements by \citet{navarrogirones2026} and the recent SPHEREx measurement for red spheroidal galaxies \citep{murray2026}. For clusters, we show the redMaPPer measurements of \citet{vanuitert2017} ($0.16<z<0.35)$ and \citet{shi2024}. Again, to make a fair comparison, we normalize by their respective mean ellipticities.\footnote{For the UNIONS samples and the \citet{shi2024} clusters, we obtain the mean ellipticities $\langle |E| \rangle$ from the per-component dispersion $\sigma_E$, assuming a Rayleigh distribution, $\langle |E| \rangle = \sqrt{\pi/2}\,\sigma_E$ (for \citet{shi2024} after converting their RMS distortion to shear with their responsivity). For SPHEREx and PAUS, they were provided by C.~Murray and D.~Navarro-Giron\'es, respectively (priv.\ comm.), and for the \citet{vanuitert2017} clusters we use the mean ellipticities listed in their Table~1.} We also compare with the multiplet measurements of \citet{lamman2026}, which are orientation only and thus have $\langle |E|\rangle=1$. We rescale all amplitudes to the $C_1 \rho_{\rm crit} = 0.0134$ convention and the FLAMINGO $\Omega_{\rm m,0}$. The number density of shape tracers is computed by dividing their total number by the comoving volume, estimated as $V = A(\pi/180)^2[\chi^3(z_{\max} )-\chi^3(z_{\min} )]/3$, where $A$ is the survey area in square degrees and $\chi(z)$ is the comoving distance at redshift $z$.  We show multiplets at $z=0.5$, constructed from galaxy samples with $N_\star>50$ and $N_\star>300$ in redshift space, so the effect of RSD on the amplitude is included. The number densities of these underlying galaxy samples are comparable to those of the DESI BGS sample at $z=0.3$ and the DESI LRG sample, respectively. We overplot the expected SNR for $w_{m+}$ on scales of $70$--$500\,\mathrm{Mpc}$.\footnote{Assuming a Gaussian covariance with shape noise only, at $z=0.5$, ${\rm SNR}\simeq 0.22\,(A_{\rm IA}/\sigma_E)[\bar n/(10^{-4}\,{\rm Mpc}^{-3})]^{1/2}[V/(1\,{\rm Gpc}^{3})]^{1/2}$, where $\sigma_E$ is the per-component ellipticity dispersion. Using $\langle|E|\rangle=\sqrt{\pi/2}\,\sigma_E$, the prefactor becomes $0.28$ when normalizing $A_{\rm IA}$ by $\langle|E|\rangle$.} Although not directly observable, $w_{m+}$ serves as a proxy for comparing the SNR across probes, avoiding the difficulty of adopting a common position tracer and the associated dependence on galaxy bias. Note that sample variance, which primarily affects the higher-SNR measurements, is not included. 

We see that the DESI BGS and LRG multiplets exhibit amplitudes comparable to those of their FLAMINGO counterparts with similar number density. Among the shape tracers, only the SPHEREx sample approaches the constraining power of multiplets, owing to its very high number density. Nevertheless, the multiplet sample with $N_\star>50$ achieves a substantially higher expected SNR. Multiplets are thus a particularly efficient tracer of alignments, especially when large numbers of lower-mass galaxies can be included. Furthermore, multiplets can be identified across a broad range of redshifts, provided that sufficiently dense galaxy samples are available, whereas massive, strongly aligned systems become increasingly rare towards higher redshifts. 
 
\section{Discussion and conclusions}\label{sec:concl}

Galaxy multiplets are a novel probe of large-scale structure. Their shapes are biased tracers of the large-scale tidal field and can be measured from galaxy positions alone. In FLAMINGO, their two-point alignment statistics reach two to three times the signal-to-noise ratio of massive galaxies or galaxy clusters in the same volume, mainly because multiplets make use of the more numerous lower-mass galaxies. Accounting for their different mean ellipticities, multiplets align several times more strongly than observed galaxy samples at similar number density.

Similarly to galaxy shapes, we have demonstrated here that not only their two-point but also three-point statistics are described well by the effective field theory of the large-scale structure, finding that the third-order aperture statistics, which probe the bispectrum of alignments, are well described above scales of $R \simeq 30$ Mpc, where we recover the large-scale linear alignment amplitude $b_K$ in percent-level agreement with independent two-point measurements. 

We have compared the quadratic bias parameters with the predictions of the linear Lagrangian bias ansatz. Large multiplets ($n \geq 11$) follow these co-evolution relations about as well as galaxy shapes do, whereas for samples that include small multiplets ($n \geq 2$) the density weighting $b_{\delta K}$ is close to zero at $z = 0$, well below the prediction. This discrepancy becomes smaller at higher redshift. For all tracers, we find $b_t \simeq 2\,b_K$, below the co-evolution value of $2.5\,b_K$.

Multiplets are formed out of the galaxy position field. This suggests that the information they contain is a compressed form of higher-order statistics of galaxy clustering. For example, for multiplets consisting of galaxy pairs, the correlation of a multiplet shape with a galaxy position measures a compressed clustering bispectrum, and the autocorrelation of two multiplet shapes measures a compressed trispectrum. However, the advantage of multiplet alignments is the reduction of dimensions in the correlation function, which makes estimation and model fitting more tractable. 

Describing multiplet intrinsic alignments within the EFT framework provides a systematic expansion to a given perturbative order, allowing for the consistent treatment of nonlinear effects and extensions beyond standard cosmology. This lays the groundwork for a full-shape analysis of multiplet alignment correlations, exploiting their scale and configuration dependence to constrain cosmology and probe fundamental physics.

\begin{acknowledgements}
We thank Thomas Bakx for useful discussions and constructive feedback on a draft of this manuscript, Claire Lamman for her valuable comments on a draft and for providing early access to her updated DESI DR2 measurements, Mateo Rodr\'iguez for his assistance during the early stages of this project, and Calum Murray and David Navarro-Giron\'es for sharing the mean ellipticities of their respective SPHEREx and PAUS samples. This work has been (partly) funded by the Leiden University Fund. This publication is part of the project ``A rising tide: Galaxy intrinsic alignments as a new probe of cosmology and galaxy evolution'' (with project number VI.Vidi.203.011\footnote{\url{https://www.nwo.nl/projecten/lsvtr90123}}) of the Talent programme Vidi which is (partly) financed by the Dutch Research Council (NWO). HH acknowledges funding from the European Research Council (ERC) under the European Union's Horizon 2020 research and innovation program (Grant agreement No. 101053992). We acknowledge the Virgo Consortium for making their simulation data available. The FLAMINGO simulations were performed using the Durham Memory Intensive system managed by the Institute for Computational Cosmology on behalf of the STFC DiRAC facility (www.dirac.ac.uk).
\end{acknowledgements}

%
\bibliographystyle{bibtex/aa}
\bibliography{references}

\begin{appendix}




\nolinenumbers

\section{Galaxy and halo sample}\label{app:galaxycatalog}

To compare our results with galaxies and dark matter haloes in the FLAMINGO simulations, we use the inertia tensors provided by the SOAP catalogue \citep{2025soap}, defined as
\begin{equation}\label{eq:it}
I_{ij} = \frac{1}{M_{1/2}} \sum_{n=1}^{N} m^{(n)} x_i^{(n)} x_j^{(n)},
\end{equation}
where the sum runs over the bound star (dark-matter) particles within the stellar (dark-matter) half-mass radius, $x^{(n)}_i$ is the position of particle $n$ relative to the subhalo centre, and $M_{1/2}$ is the total mass of these particles. We use the non-iterative tensors. 

We project the inertia tensors onto the $xy$-plane of the simulation box, corresponding to a projection along the $z$-axis, by retaining only the components with $i,j \in \{x,y\}$. We then compute the complex ellipticities as
\begin{equation}
E = E_1 + { i}E_2
= \frac{I_{xx}-I_{yy}+2{i}I_{xy}}
{I_{xx}+I_{yy}},
\end{equation}
which corresponds to $E = (1-q^2)/(1+q^2)\,{\rm e}^{2{\rm i}\phi}$, where $q$ is the projected minor-to-major axis ratio and $\phi$ is the position angle of the major axis. Note that this is different from Eq. \eqref{eq:secmoment}, as we normalize by the 2D trace, as for galaxies the 3D trace is unobservable. Furthermore, we do not include any responsivity factor commonly included in lensing analyses.

We then select galaxies (and their corresponding dark matter haloes) containing more than 300 stellar particles ($N_\star > 300$) to ensure that their shapes are well resolved. This yields a sample of approximately five million galaxies, of which around one million are satellites. 

\section{2PCF and 3PCF}\label{app:npcf}
We estimate the correlation functions using {\tt TreeCorr}. In this section we describe our exact implementation.

\begin{figure}
    \centering
    \includegraphics[width=\linewidth]{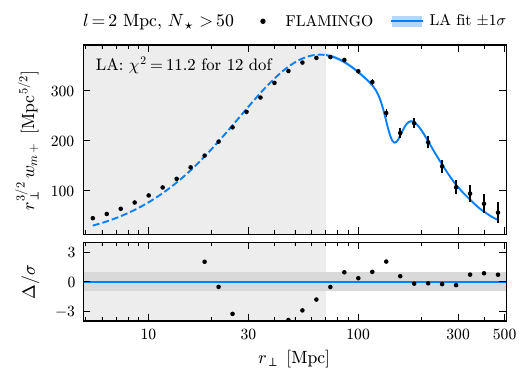}
    \caption{The two-point correlation function $w_{\rm m+}$ between the shapes of $l=2$ Mpc FoF multiplets and the positions of dark matter particles, compared with a linear alignment model. The model gives a good fit to the data at large scales, as indicated by the reduced $\chi^2$. }
    \label{fig:wmp}
\end{figure}

The projected correlation function, $w_{\mathrm{m}+}(r_\perp)$, is estimated as
\begin{equation}
w_{\mathrm{m}+}\left(r_\perp\right) =2\Pi_{\rm max}
\left[\frac{S^+D(r_\perp)-S^+R(r_\perp)}{RR(r_\perp)}\right],
\end{equation}
where $S^+D$ and $S^+R$ are the sums of the projected ellipticity components over multiplet--dark matter and multiplet--random pairs, respectively, and $\Pi_{\max}$ denotes the maximum line-of-sight separation. Specifically,
\begin{equation}
S^{+} X\left(r_\perp\right)=\sum_{(i, j) \in \mathcal{P}_X} \operatorname{Re}\left[E_{\mathrm{c}, i} \, e^{-2 i \beta_{i j}}\right], \quad X \in\{D, R\} .
\end{equation}
Here, $\beta_{ij}$ is the polar angle of the projected separation vector from multiplet $i$ to object $j$. $\mathcal{P}$ denotes the set of pairs consisting of an element from catalogue $X$ and a multiplet, with transverse separations falling within the $r_\perp$ bin and line-of-sight separations not exceeding $\Pi_{\rm max}$. The quantity $RR$ denotes the random--random pair counts, computed using a random catalogue of 30 million points. All pair counts are normalised by the total number of pairs of the corresponding catalogues. Our measurement of $w_{m+}$ for $l=2\,\mathrm{Mpc}$ FoF multiplets is shown in Fig.~\ref{fig:wmp} as an example. For $w_{gg}$, we use the standard \citet{landy1993} estimator
\begin{equation}
w_{gg}\left(r_\perp\right) =2\Pi_{\rm max}
\left[\frac{DD(r_\perp)-2DR(r_\perp)+RR(r_\perp)}{RR(r_\perp)}\right].
\end{equation}

For three-point statistics, we need to pick a projection axis that depends on the triplet. We use the $\times$-projection introduced by \citet{Porth2024} (not to be confused with the cross component $E_\times$). For a triangle formed by multiplet $i$, placed at the origin vertex, and matter tracers $j$ and $k$, the reference direction of the multiplet is
\begin{equation}
    \beta = \frac{1}{2}\left(\beta_{ij}+\beta_{ik}\right),
\end{equation}
where $\beta_{ij}$ and $\beta_{ik}$ are the polar angles of the projected separation vectors from $i$ to $j$ and from $i$ to $k$. The reference direction is thus the bisector of the interior angle of the triangle at the multiplet. We then follow the approach in \citet{vedder2026} and use the following estimator 
\begin{equation}
G\left(r_\perp^{(1)},r_\perp^{(2)},\phi\right)=
\frac{SDD\left(r_\perp^{(1)},r_\perp^{(2)},\phi\right)}{RRR\left(r_\perp^{(1)},r_\perp^{(2)},\phi\right)},
\end{equation}
where $SDD$ is defined as
\begin{equation}
SDD\left(r_\perp^{(1)}, r_\perp^{(2)}, \phi\right)
 =-\sum_{(i,j,k)\in\mathcal{T}} E_{c,i}\,{e}^{-{i}\left(\beta_{ij}+\beta_{ik}\right)},
\end{equation}
where $\mathcal{T}$ is the set of triplets of a multiplet $i$ and two distinct dark matter particles $j\neq k$ with $|\boldsymbol{r}_{\perp,ij}|\in r_\perp^{(1)}$, $|\boldsymbol{r}_{\perp,ik}|\in r_\perp^{(2)}$, and opening angle $\phi\equiv\beta_{ik}-\beta_{ij}$ in the corresponding bin, where the line-of-sight distances $r_{\parallel,ij}$ and $r_{\parallel,ik}$ are less than $\Pi_{\rm max}$. In this work, we keep the maximum line of sight distance fixed to 20 Mpc. Note that in principle, to get an estimate of the connected 3PCF, one needs to subtract combinations involving randoms, e.g. $SRD$. However, as these will be nulled by the aperture statistics, we do not consider these here.  

To efficiently compute these 3PCFs we estimate them using a multipole expansion as implemented in {\tt TreeCorr}. This allows for a significant speedup, as demonstrated by \citet{chen2005,slepian2015, philcox2022} for clustering correlation functions, and then extended to spin-2 correlations by \citet{Porth2024}. Specifically, we measure the 3PCF on a logarithmic grid spanning 0.41 Mpc to 560 Mpc, with a logarithmic bin width of 0.1. The lower bound of $0.41\,\mathrm{Mpc}$ avoids empty bins in the random triplet counts at small separations, which would otherwise require a substantially larger random catalogue. The upper bound of $560\,\mathrm{Mpc}$ corresponds to one-fifth of the box size, $L = 2.8\,\mathrm{Gpc}$. For the opening angle,  we use $n_{\rm max}=100$, which we convert into 200 bins in $\phi$ spanning 0 to $2\pi$.

\section{Covariance and parameter estimates}\label{app:covariance}
We obtain our error bars via jackknife leave-one-out resampling (e.g. \citealt{norberg2009})
\begin{equation}
\widehat{{C}}_{\mathrm{JK}}=\frac{N_{\mathrm{JK}}-1}{N_{\mathrm{JK}}} \sum_{k=1}^{N_{\mathrm{JK}}}\left(\mathbf{d}^{(k)}-\overline{\mathbf{d}}\right)\left(\mathbf{d}^{(k)}-\overline{\mathbf{d}}\right)^{\top},
\end{equation}
where $\mathbf{d}^{(k)}$ is the data vector measured with jackknife region $k$ removed and $\overline{\mathbf{d}}$ is the mean of the $N_{\rm JK} = 192$ realisations; the regions are $4 \times 4 \times 12$ sub-volumes of the box ($700 \times 700 \times 233$ Mpc). For the 2PCFs we follow the `match' weighting scheme of \citet{Mohammad2022}, as implemented in {\tt TreeCorr}. In jackknife realisation $k$, pairs with both objects in region $k$ are excluded, while pairs with exactly one object in region $k$ are retained with a reduced weight $w = 1 - N_{\rm JK}/[2+\sqrt{2}\,(N_{\rm JK}-1)] \simeq 0.29$. This weighting mitigates the overestimation of the noise contribution to the covariance that arises when cross-region pairs are excluded entirely. For the 3PCF, realisation $k$ excludes all triangles whose shape vertex lies in region $k$.

We define the correlation matrix
\begin{equation}
\widehat{R}_{i j}=\frac{\widehat{C}_{\mathrm{JK}, i j}}{\sqrt{\widehat{C}_{\mathrm{JK}, i i} \widehat{C}_{\mathrm{JK}, j j}}} .
\end{equation}
Jackknife methods lead to a noisy estimate of the covariance matrix. Following \citet{gaztanaga2005}, the uncertainty in each element of the correlation matrix can be approximated as
\begin{equation}
     \Delta \widehat{R}_{ij} \sim \sqrt{\frac{2}{N_{\rm JK}}}.
\end{equation}
In our case, even for a relatively coarse grid of just three $R$ values, corresponding to a data vector with only 18 elements, the smallest eigenvalues already lie well below this threshold. Hence, the covariance matrix must be regularized before it can be used for parameter estimation. For our fiducial analysis, we adopt a shrinkage estimator \citep{Schäfer2005,pope2008}, which suppresses noisy off-diagonal correlations while preserving the diagonal variances:
\begin{equation}
\widehat{C}_{\alpha,ij} =
\sqrt{\widehat{C}_{\mathrm{JK},ii}\widehat{C}_{\mathrm{JK},jj}}
\left[(1-\alpha)\widehat{R}_{ij}+\alpha\delta_{ij}\right],
\end{equation}
where $\widehat{R}_{ij}$ is the jackknife correlation matrix and $\alpha$ controls the degree of shrinkage towards a diagonal covariance matrix. In the eigenbasis of $\widehat{R}$ this maps each eigenvalue $\lambda$ to $(1-\alpha)\lambda + \alpha$, which caps the weight of the nearly degenerate directions. We adopt $\alpha=0.3$ as our fiducial choice and verify that our results are insensitive to reasonable variations in this parameter. Using the resulting regularized covariance matrix, we estimate the model parameters through generalized least squares (GLS). Since our model is linear in its parameters, the best-fitting parameters can be obtained analytically, $\hat{\mathbf{p}} = A\,\mathbf{d}$ with $A = (X^\top \widehat{C}_\alpha^{-1} X)^{-1} X^\top \widehat{C}_\alpha^{-1}$, where $X$ contains the model predictions. Applying the same estimator to each jackknife realisation, $\hat{\boldsymbol p}^{(k)} = A\,\boldsymbol d^{(k)}$, gives the parameter covariance $\widehat{C}_{\hat p} = A\,\widehat{C}_{\rm JK}A^\top$.

\begin{figure}
    \centering
    \includegraphics[width=\linewidth]{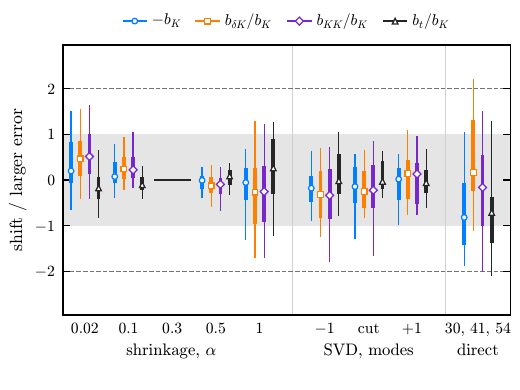}
    \caption{The distribution of differences in parameter estimates relative to the fiducial shrinkage method with $\alpha = 0.3$, for all samples in Fig. \ref{fig:2pt3ptbk}. We compare five shrinkage configurations, ranging from nearly no shrinkage to diagonal weighting, as well as the SVD method, including values immediately above and below the threshold. For comparison, we also show the results obtained by directly inverting the matrix on a coarser grid, sampled at $R\in \{30,41,54\}$ Mpc. }
    \label{fig:covcomp}
\end{figure}

As an independent cross-check, we also consider regularization by a singular value decomposition (SVD), following \citet{gaztanaga2005}. In this approach, modes with singular values below the specified noise threshold $\sqrt{2/N_{\rm JK}}$ are discarded, thereby suppressing noise-dominated contributions to the inverse covariance matrix. However, SVD regularization can be less stable across realizations, as the number of retained modes may vary. In contrast, shrinkage regularization preserves information from a larger number of eigenmodes by suppressing noisy contributions rather than discarding them entirely. Its performance, however, depends on the choice of the shrinkage parameter $\alpha$. Since both approaches are imperfect and depend on some choices, we compare their results to assess their consistency and robustness against the choice of regularization method. This comparison is shown in Fig. \ref{fig:covcomp}, which presents the distribution of parameter shifts relative to our fiducial method, normalised  by the larger of the two corresponding standard deviations. While the choice of covariance estimator introduces some variation in the inferred parameters, the shifts generally scatter around the fiducial values and typically remain below $1\sigma$, with only the direct estimator having samples that differ by $2\sigma$. This is consistent with the different estimators assigning different weights to noise in the data. The direct covariance estimator exhibits the largest deviations, with a tendency towards systematically lower parameter values. This behaviour may partly reflect the poor conditioning of the unregularized covariance matrix.

A benefit of the SVD approach is that it yields a well-defined number of degrees of freedom. Hence, it is a useful space to calculate the reduced chi squared of the model
\begin{equation}
    \chi^{2}_{\rm red} = \frac{\chi^{2}(\hat{\boldsymbol{p}})}{N_{\rm d.o.f.}} ,
    \qquad
    N_{\rm d.o.f.} = N_{\rm bin, SVD} - N_{\rm par} ,
\end{equation}
where $\chi^2$ is evaluated at the fiducial best fit $\hat{\boldsymbol p}$ in the SVD-regularized space, $N_{\rm bin,SVD}$ denotes the number of retained SVD modes, and $N_{\rm par}$ is the number of fitted model parameters.

The inverse of the $N_{\rm bin,SVD}$ retained modes is multiplied by $h = (N_{\rm JK} - N_{\rm bin,SVD} - 2)/(N_{\rm JK} - 1)$, derived by \citet{Hartlap2007} for independent realisations and applied to jackknife covariances as an empirical approximation \citep{Favole2021}; with 7--10 retained modes, $h \simeq 0.95$, so this choice has little effect.

As a null test, we apply the same analysis to the cross component $\langle NNM_\times\rangle$, which should vanish  \citep{vedder2026}. For the 38 samples of Fig. \ref{fig:2pt3ptbk}, its $\chi^2$ with respect to zero has a mean reduced value of 0.99 (median 0.92, as expected for 8--10 retained modes), with 1 of the 38 samples at $p<0.05$, consistent with noise alone.

For the two-point measurements, the data vectors are much shorter than the number of jackknife realisations, so we invert the jackknife covariance matrix directly, applying the same factor $h$ with $N_{\rm bin,SVD}$ replaced by the number of data points ($h \simeq 0.93$).

\section{Impact of selection effects}\label{app:selectioneffects}
\begin{figure*}
    \centering
    \includegraphics[width=\linewidth]{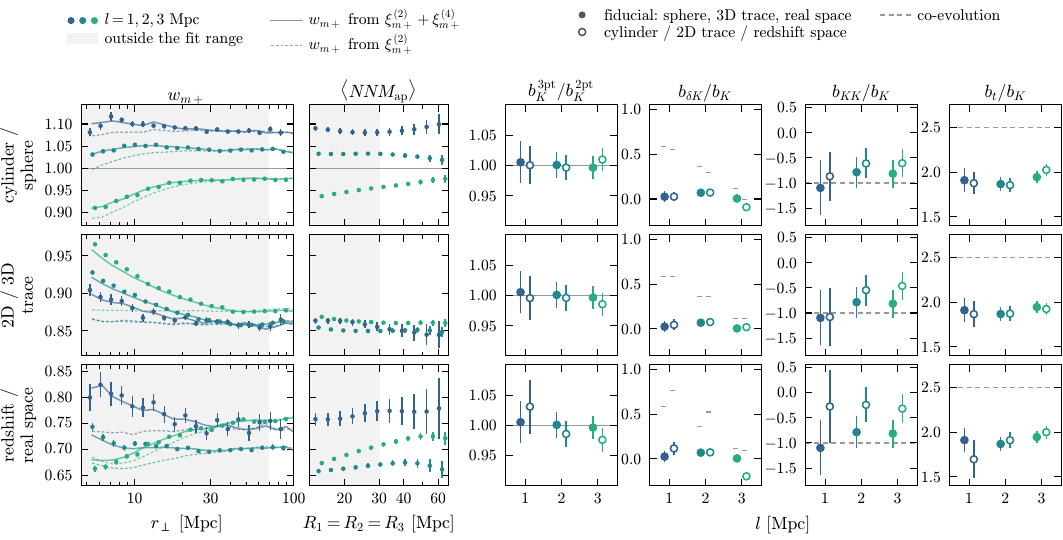}
    \caption{Impact of the multiplet selection on the measurements and fitted bias parameters ($n\geq2$, $z=0$). Each row compares the fiducial sample (spherical linking in real space, shapes normalised by the 3D trace) with one alternative at the same $l$: cylindrical linking (top), the 2D trace (middle), and linking and shapes in redshift space, with multiplet positions kept in real space (bottom). The left columns show the ratio to the fiducial $w_{m+}$ and $\langle NNM_{\rm ap}\rangle$, with scales outside the fit range shaded. Lines show $w_{m+}$ projected from the multipoles, dotted from $\xi^{(2)}_{m+}$ alone and solid from $\xi^{(2)}_{m+} + \xi^{(4)}_{m+}$. The right columns show the bias parameters of both samples, with the co-evolution predictions as grey dashed lines.}
    \label{fig:selectioneffects}
\end{figure*}
Our modelling assumes that the underlying three-dimensional multiplet shape field is statistically isotropic and that its normalization transforms as a scalar under three-dimensional rotations. However, several observational and methodological effects can introduce additional dependencies on the LOS direction that are not captured by this description.

First, observations are performed in redshift space, where peculiar velocities distort the inferred galaxy positions along the LOS. Second, the multiplet-finding algorithm itself can introduce an orientation-dependent selection effect: cylindrical linking introduces a preferred line-of-sight direction, even when the transverse and line-of-sight linking lengths are equal. This can result in an orientation-dependent selection of multiplets. Since multiplet orientations are correlated with the underlying tidal field, such anisotropic selection can in principle bias the measured alignment signal if not taken into account, similar to the orientation-dependent selection effects discussed by \citet{hirata2009}. Finally, observed projected shapes are commonly normalised  by the two-dimensional rather than the three-dimensional trace of the inertia tensor,
\begin{equation}\label{eq:secmoment2d}
E^{2D}_c \equiv E^{2D}_{c,1}+iE^{2D}_{c,2}
=\frac{Q_{xx}-Q_{yy}+2iQ_{xy}}{Q_{xx}+Q_{yy}}.
\end{equation}
Unlike the three-dimensional trace, this normalization is not a scalar under general three-dimensional rotations and therefore introduces additional LOS-dependent contributions to the projected shape field, as discussed by \citet[Appendix B]{bakx2023}. These contributions are not accounted for by the standard projection of a statistically isotropic three-dimensional shape field and may require additional LOS-dependent operators in the theoretical description.

In this Appendix, we first adopt a practical approach and assess whether our conclusion would have changed had we conducted the same analysis in the presence of such effects. We first measure our statistics using several catalogues, each incorporating one of these effects, and compare the results to the fiducial case, defined using the 3D trace and spherical linking in real space. This comparison is shown in Fig. \ref{fig:selectioneffects}. We find that all of these effects can alter the scale dependence of the measured data vectors, leading to corresponding shifts in the inferred bias parameters. However, the interpretation of these shifts requires some care. While the comparison between the 2D and 3D traces is performed on the same multiplet population, both selection in redshift space and cylindrical linking alter the selected population itself. Consequently, the underlying bias parameters may differ from those of the fiducial sample, and the observed shifts do not necessarily indicate a systematic bias in their inference. Although the shifts in the inferred bias parameters remain relatively small over our fitting range, and the two-point and three-point $b_K$ remain in agreement, the changes in scale dependence can become substantial on smaller scales. 

Since both cylindrical linking and linking in redshift space alter the selected multiplet population, complicating the interpretation of Fig. \ref{fig:selectioneffects}, we also measure the hexadecapole of the 2PCF as a more direct probe of anisotropic effects. In our EFT model, all two-point matter--shape contributions share the same line-of-sight dependence, $(1-\mu^2)$ \citep{bakx2023}, corresponding to the lowest-order multipole ($\ell=2$) in a spin-2 expansion of the 2PCF in associated Legendre polynomials. Consequently, the hexadecapole ($\ell=4$) of the multipole correlation function introduced by \citet{singh2024} is expected to vanish in the absence of anisotropic effects. Its measurement therefore provides a natural null test of our isotropic EFT model, in the spirit of those presented in Appendix B of \citet{bakx2023}.

To construct this null test, we first estimate the line-of-sight-dependent 2PCF as
\begin{equation}
    \xi_{\mathrm{m}+}(r,\mu) =
    \frac{S^+D(r,\mu)-S^+R(r,\mu)}
    {RR(r,\mu)},
\end{equation}
where $r$ denotes the three-dimensional pair separation and $\mu$ is the cosine of the angle between the separation vector and the line of sight. We measure this correlation function using {\tt MeasureIA}\footnote{\url{https://github.com/MarloesvL/measure_IA}} \citep{vanheukelum2026measureia}.

Following \citet{singh2024}, we subsequently convert this into the hexadecapole of the 2PCF by projecting onto the associated Legendre polynomial of degree $\ell=4$ and order $s=2$,
\begin{equation}
    \xi_{\mathrm{m}+}^{(4)}(r) =
    \frac{1}{80}
    \int_{-1}^{1} \mathrm{d}\mu\,
    \mathcal{L}_{4}^{2}(\mu)\,
    \xi_{\mathrm{m}+}(r,\mu),
\end{equation}
where $\mathcal{L}_{4}^{2}(\mu)=\frac{15}{2}(1-\mu^2)(7\mu^2-1)$. By orthogonality of the associated Legendre polynomials, this statistic is insensitive to contributions proportional to $(1-\mu^2)$ and hence vanishes identically for our isotropic EFT predictions.

\begin{figure}
    \centering
    \includegraphics[width=1\linewidth]{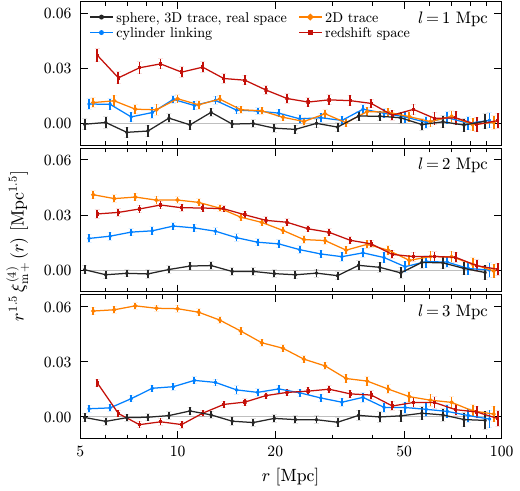}
    \caption{Measurements of the hexadecapole of the 2PCF for multiplets constructed with linking lengths $l \in \{1, 2, 3\}$\,Mpc. We compare the fiducial sample (spherical linking in real space, shapes normalised by the 3D trace) with cylindrical linking, the 2D trace, and linking in redshift space, each of which changes one of these choices. For the cylindrical linking, we use the same transverse and line-of-sight linking length, $l_\perp = l_\parallel = l$. In all cases, the multiplet positions are computed from the real-space positions of the member galaxies; for linking in redshift space, the shapes are computed from their redshift-space positions. }
    \label{fig:hexadecapole}
\end{figure}

The multipole measurements can then also be connected to the projected $w_{m+}$ statistic by integrating them \citep{singh2024}
\begin{equation}
w_{m+}^{(\leq L)}\left(r_{\perp}\right)=2 \sum_{\ell=2,4, \ldots}^L \int_0^{\Pi_{\max }} \mathrm{d} \Pi \, \xi_{m+}^{(\ell)}(r) \mathcal{L}_{\ell}^2\left(\frac{\Pi}{r}\right).
\end{equation}
We present our measurements of the hexadecapole in Fig. \ref{fig:hexadecapole}. We find a non-zero hexadecapole in all cases except for the spherical selection in real space, for which the measurements are consistent with zero. 

Interestingly, the contribution from the 2D trace normalization is considerably stronger than that found for haloes (see \citealt{bakx2023,bakx2026}). This is consistent with the suggestion of \citet{bakx2023} that the effect scales with the linear alignment amplitude, although the very different selection process of multiplets and their much larger spatial extent, up to several Mpc, may also play a role.

On larger scales, the hexadecapole approaches zero in all cases, suggesting that the additional scale dependence becomes important primarily on nonlinear scales. This is also mirrored in the multipoles projected to $w_{m+}$ in Fig. \ref{fig:selectioneffects}, where the effect becomes small on large scales. We also note that for the 2D trace, all of the change in scale dependence is recovered by including the hexadecapole, which is to be expected given that the choice of trace does not affect the population. For the RSD and cylinder selection, part of the scale dependence in $w_{m+}$ cannot be explained by the hexadecapole, indicating that this difference is likely due to the different populations. Nevertheless, there is still a notable change between the solid and dotted lines that is caused by the non-zero hexadecapole.

These results highlight the importance of consistently modelling LOS-dependent effects when exploiting the information content of the 2PCF, even in the mildly nonlinear regime. Given the inevitable presence of RSD in observational data, accounting for such contributions may be particularly important for observational analyses. A more complete theoretical treatment along the lines of \citet{agarwal2021,akitsu2026, kurita2026rsd} would therefore be valuable.

\section{Comparison of SNRs}\label{app:snr}
\begin{figure}
    \centering
    \includegraphics[width=\linewidth]{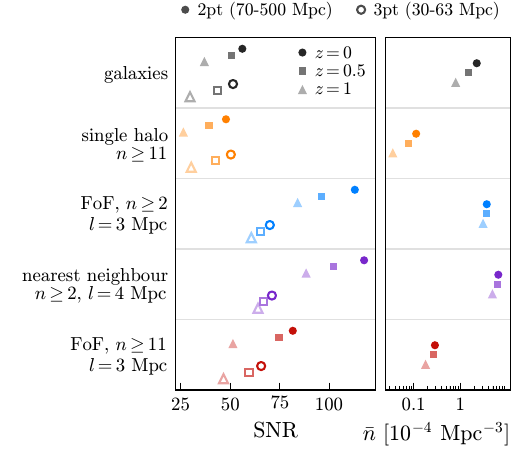}
    \caption{Comparison of the SNR and number densities of galaxies and multiplets. For multiplets, we show the FoF $l=3$ Mpc and nearest neighbour $l=4$ Mpc multiplets, made from galaxies with $N_\star>50$, and compare them with galaxies with $N_\star>300$ and the $n\geq11$ single-halo multiplet sample, which resembles a galaxy cluster catalogue. In this case, we obtain the SNR as the significance of the bias parameters: for two-point, we calculate $|b_K|/\sigma_{b_K}$, while for three-point, we calculate $\sqrt{p^T C^{-1} p}$, with $p$ the vector containing the four bias parameters and $C$ its covariance.}
    \label{fig:snr}
\end{figure}
In Fig.~\ref{fig:snr}, we compare the SNR of our tracer samples. The multiplets, built from all galaxies with $N_\star > 50$, consistently reach higher SNRs than the shapes of the more massive galaxies ($N_\star > 300$), with the largest gains for the two-point statistics (a factor of $\sim$2 at $z = 0.5$). For the three-point statistics the gain is more modest, a factor of $\sim$1.4--1.5 at z $\leq$ 0.5, rising to $\sim$2 at z = 1. This may be because the multiplets carry a much weaker density weighting than massive galaxies (Fig. \ref{fig:quadraticbias}), which lowers their relative three-point signal. The gain is largest at $z = 1$, where the number density of massive galaxies drops faster than that of the lower-mass galaxies that make up the multiplets: between $z = 0$ and 1 it falls by a factor of 2.8 for $N_\star > 300$, against 1.3 for $N_\star > 50$. Most of the gain therefore comes from the multiplets' use of the more numerous lower-mass galaxies: multiplets built from the same $N_\star > 300$ galaxies reach SNRs comparable to those of the galaxy shapes, within $\sim$10\% in two-point and up to 25\% higher in three-point statistics at $z = 0.5$.

\FloatBarrier 
\clearpage

\end{appendix}
\end{document}